\documentclass[aps,physrev,reprint,groupedaddress]{revtex4-2}

\usepackage{graphicx}
\usepackage{graphics}
\usepackage[table]{xcolor}
\usepackage{amsfonts}
\usepackage{amssymb}
\usepackage{amsmath}

\usepackage{appendix}

\begin{document}


\title{Neutron-induced prompt-gamma emission ghost imaging}


\author{Andrew M. Kingston}
\email[]{andrew.kingston@anu.edu.au}
\thanks{corresponding author}
\altaffiliation{National Laboratory for X-ray Micro Computed Tomography (CTLab), Advanced Imaging Precinct, The Australian National University, Canberra, ACT 2600, Australia}
\affiliation{Department of Materials Physics, Research School of Physics, The Australian National University, Canberra, ACT 2600, Australia}

\author{Cheng-I Chiang}
\affiliation{Department of Materials Physics, Research School of Physics, The Australian National University, Canberra, ACT 2600, Australia}

\author{Wilfred K. Fullagar}
\affiliation{Department of Materials Physics, Research School of Physics, The Australian National University, Canberra, ACT 2600, Australia}

\author{Filomena Salvemini}
\affiliation{Australian Centre for Neutron Scattering, Australian Nuclear Science and Technology Organisation, Lucas Heights, NSW 2234, Australia}

\author{Joseph J.~Bevitt}
\affiliation{Australian Centre for Neutron Scattering, Australian Nuclear Science and Technology Organisation, Lucas Heights, NSW 2234, Australia}

\author{Ulf Garbe}
\affiliation{Australian Centre for Neutron Scattering, Australian Nuclear Science and Technology Organisation, Lucas Heights, NSW 2234, Australia}

\author{David M.~Paganin}
\affiliation{School of Physics and Astronomy, Monash University, Clayton, VIC 3800, Australia}

\author{Jeremy M.~C.~Brown}
\affiliation{Optical Sciences Centre, Department of Physics and Astronomy, School of Science, Computing and Engineering Technologies, Swinburne University of Technology, Hawthorn, VIC 3122, Australia}


\date{\today}

\begin{abstract}

Prompt-gamma activation analysis (PGAA) identifies elements and isotopes through characteristic gamma rays emitted following neutron interactions, but provides limited spatial information. Here, we experimentally demonstrate neutron-induced prompt-gamma emission ghost imaging (PG-GI), which combines structured neutron illumination with spatially integrated gamma-ray spectroscopy to recover element-specific emission distributions. The method was implemented at the Dingo neutron imaging instrument at the Australian Nuclear Science and Technology Organisation (ANSTO), using a translatable neutron-attenuation mask and a gamma-ray spectrometer. By correlating the measured prompt-gamma signals with the corresponding illumination patterns, we reconstructed spatial distributions of Ti and Cl. The results demonstrate the ability to distinguish materials with similar neutron attenuation and detect differences in elemental concentration. Our findings establish the feasibility of using structured neutron beams for spatially resolved elemental analysis without requiring a spatially resolving gamma-ray detector.

\end{abstract}


\maketitle


\section{Introduction}

Two- and three-dimensional (3D) elemental mapping of objects is a critical analysis technique in a number of research disciplines.  Examples include archaeology \cite{Hampai2017}, aerospace engineering \cite{Verma2025}, space science \cite{ElementalMappingOfMeteorites2023}, and material science \cite{2DelementalMapsInMaterialScience2021,3DelementalMapsInMaterialScience2022}.  Elemental mapping is also of major importance in industries such as mining \cite{ElementalMapsInMining2018} and petrochemical exploration \cite{Quarles2022}. 

\begin{figure*}[htb!]
\centering 
\includegraphics[width=\linewidth]{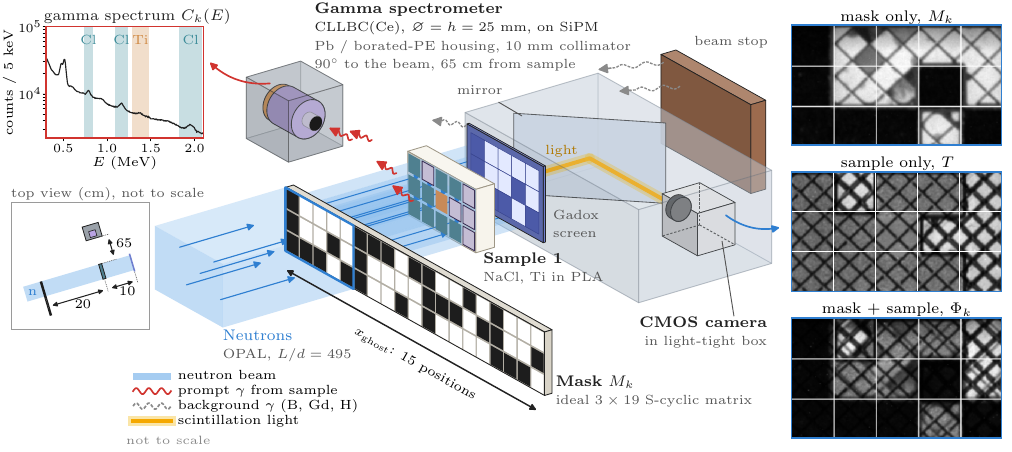} 
\caption{The experimental setup on the Dingo neutron imaging beamline. The collimated neutron beam is transmitted through the translatable mask to produce illumination patterns. The sample is irradiated by these patterns and generates characteristic gamma rays that are detected by the gamma spectrometer (CLLBC-SiPM). A radiograph of the mask and sample is recorded by the neutron detector. The gamma-ray detector is shielded by lead and borated-polyethylene blocks to minimize background contributions from neutrons and gamma rays originating from surrounding components such as the beam stop.}
\label{fig:EXPdetail} 
\end{figure*}

Through different radiation probes---namely electrons, gamma-rays, x-rays, protons, etc.---it is possible to map elemental composition and concentration of each element within a sample via the measurement of their corresponding characteristic gamma/x-rays. The two most common of these techniques, electron and x-ray induced 2D/3D x-ray fluorescence (XRF) imaging \cite{fitzgerald1968solid, boisseau1987fluorescence}, employ finely focused beams (or probes) to raster-scan samples, producing elemental maps with spatial resolutions approaching the probe size. However, due to the high self-absorption of fluorescing x-rays, these techniques are typically limited to small ($<$ 10~mm diameter) samples and the elemental sensitivity is limited to higher atomic numbers (e.g., $Z \ge 16$).  

The nuclear-physics counterpart of 2D/3D XRF imaging is neutron-induced characteristic prompt- and delayed-gamma-ray-based 2D/3D elemental mapping, known as prompt gamma neutron activation analysis (PGAA) and neutron activation analysis (NAA), respectively \cite{kasztovszky2006pgaa, belgya2008first}. Since both the incident and emitted radiation in this nuclear stimulated case are typically more highly penetrating than those for XRF imaging, larger and more diverse samples can be explored. Prompt-gamma activation imaging (PGAI) \cite{kis2016prompt, Hei2021}, the spatially resolved extension of PGAA, has been combined with neutron tomography at the Budapest Neutron Centre \cite{szentmiklosi2010upgrade, szentmiklosi2016fifteen, szentmiklosi2024improved} and at Forschungs-Neutronenquelle Heinz Maier-Leibnitz (FRM II) \cite{schulze2013ancient}, giving quantitative 2D elemental maps and qualitative 3D distributions. These facilities utilize a highly collimated neutron beam to raster-scan samples, and the measured emitted prompt gamma-rays from the sample (recorded using a high purity germanium gamma-ray detector) are employed to reconstruct spatial and element information. As with all collimated raster-scanning imaging techniques, here the spatial resolution and elemental/isotope detection threshold are directly linked to the time taken at each irradiation position due to the beam's fixed neutron flux. This results in long scan times for both radiography (several hours \cite{kis2015nips}), and even longer scan times ($>$ 1 day per sample \cite{schulze2010prompt}) for full tomography of a sample that may be activated to such an extent that it could take days to months to decay back down to safe levels.

Here we develop an elemental mapping technique which employs neutron-beam illumination to simultaneously measure the structure and composition of samples,
whilst relaxing the direct link between spatial resolution and per-position dwell time that limits raster-scanning approaches.
In particular, we show how to {\em augment the compositional information from PGAA to include positional information, via a computational imaging technique known as ghost imaging}. 

Classical ghost imaging (GI) \cite{erkmen2010ghost, Shapiro2012, Padgett2017} is a computational imaging technique in which an object is illuminated with a sequence of spatial patterns and a detector records a corresponding sequence of spatially integrated measurements, commonly referred to as ``bucket values''. An image of the object is reconstructed from the correlations between the illumination patterns and bucket values, rather than being measured directly by a pixelated detector. Since the initial classical GI demonstrations that utilized visible light \cite{bennink2002two}, the application domain of the method has advanced to now encompass x-rays \cite{Yu2016fourier, pelliccia2016experimental, zhang2018table, PellicciaIUCrJ}, electrons \cite{li2018electron}, and neutrons \cite{kingston2020neutron, he2021single}. We note that related correlation-based techniques employing temporal rather than spatial modulation have been used in neutron experiments for decades \cite{NeutronTemporalGI1, NeutronTemporalGI2, NeutronTemporalGI3, NeutronTemporalGI4, NeutronTemporalGI5, NeutronTemporalGI6}. Moreover, while the earliest demonstrations of GI measured object transmission functions \cite{bennink2002two}, the underlying framework is applicable to any measurable interaction between the probing radiation and the object, including diffraction \cite{ferri2005high}, reflection and scattering \cite{meyers2008ghost}, and emission processes \cite{tian2011fluorescence}.  

Emission GI is particularly attractive for elemental mapping because the bucket values can be formed from element-specific spectral lines, allowing spatial and compositional information to be recovered simultaneously. This concept was demonstrated for x-ray fluorescence (XRF) imaging in 2022 \cite{Klein2022chemical}, where characteristic elemental fluorescence lines served as the bucket measurements. 

Single-pixel elemental imaging with neutron-induced gamma rays has recently been demonstrated using random gamma-ray masks in front of the detector \cite{cheng2025single}, and resonant neutron ghost imaging has produced isotope-specific transmission images \cite{xie2025simultaneous}. In our work, instead, the neutron illumination itself is patterned, and the prompt-gamma emission provides the bucket values. This is advantageous since a few millimeters of boric acid is enough to modulate thermal neutrons, whereas masks for MeV gamma rays require centimeters of heavy metal. It is also directly analogous to XRF-GI, with element- (or isotope-) specific neutron-induced prompt gamma-ray emissions providing the bucket values used for image reconstruction. The concept was outlined as future work in our 2020 paper on neutron ghost imaging \cite{kingston2020neutron}. Here we report on our first-of-its-kind experimental proof-of-concept for such neutron-induced prompt-gamma emission ghost imaging (PG-GI). This experiment was undertaken on the Australian Nuclear Science and Technology Organisation's (ANSTO) Dingo neutron imaging beamline (Lucas Heights, Australia).   

We close this introduction with a brief outline of the remainder of the paper. Section \ref{sec:method} explains our instrument setup and the experimental method. Section \ref{sec:PGGI-image-recon-and-analysis} first explains the data preprocessing steps for extracting both (i) GI illumination patterns from experiment radiographs and (ii) GI bucket values from prompt-gamma spectra photopeaks of each element that is present in the sample. It then presents our PG-GI reconstruction algorithm. Section \ref{sec:results} details the two samples which were designed and fabricated to test the performance of PG-GI. Our measured data is also presented in this section, along with the results from preprocessing, and the actual PG-GI reconstructions and associated analysis. The remaining two sections are devoted to a discussion (Sec.~\ref{sec:discussion}) together with our key conclusions and suggestions for future work (Sec.~\ref{sec:conc}).

\section{Instrumentation and Experimental Method}
\label{sec:method}

Here we explain the experimental setup for PG-GI, followed by a description of the experimental procedure we employed. The setup
is comprised of five principal components, as covered in Sec.~\ref{sec:instrument}. The three-phase PG-GI experimental procedure is then explained in Sec.~\ref{sec:experimentMethod}.

\subsection{Instrument overview}
\label{sec:instrument}

Our prompt-gamma emission ghost-imaging instrument was developed for the Dingo neutron imaging beamline at the Open Pool Australian Lightwater (OPAL) reactor of the Australian Centre for Neutron Scattering (ACNS) \cite{Garbe2015, Garbe2017}. An overview of the experimental setup is shown in Fig.~\ref{fig:EXPdetail}. It can be separated into five primary components: 1) polyenergetic neutron source, 2) translational neutron field modulating mask, 3) sample stage, 4) neutron radiography detector, and 5) collimated prompt gamma-ray radiation detector.  Below we detail each component in turn.

\subsubsection{Polyenergetic neutron source} Our PG-GI instrument utilizes the open-pool reactor-based neutron source of the Dingo neutron imaging beamline at ACNS \cite{Garbe2015,Garbe2017}. Here a thermal-neutron polyenergetic spectrum with maximum intensity at wavelength $1.5$ \AA ~is obtained through the use of a 90~mm$\,\times\,$90~mm$\,\times\,$30~mm sapphire filter composed of several superoptical-quality crystals with the [001] axis parallel to the incoming beam to filter out epithermal neutrons. A two-section 4.5~m long flight tube filled with He gas at ambient pressure (1 bar) is used to reduce neutron scatter by air from the exit of the reactor to the start of the translational neutron-field-modulating mask. In the ``high-intensity'' configuration, the average neutron radiation flux is $4.7 \times 10^7 \textrm{n}\,\textrm{cm}^{-2} \textrm{s}^{-1}$ and has a maximum field of view of $20 \times 20$~cm$^2$ at the neutron-field-modulating mask \cite{jakubowski2023monte}. 

\subsubsection{Translational neutron-field-modulating mask} For this first experimental demonstration of PG-GI, we tailored our neutron-field-modulating mask to explore material discrimination and concentration sensitivity rather than image resolution. Our motivation for this choice was that the measurement time per patterned illumination was expected to be a limiting factor of the first series of PG-GI experiments. Accordingly, we opted to image known test objects with 1~cm feature size that could be represented with just a few pixels. We constructed a non-configurable transversely-displaced neutron-attenuation mask with similar feature sizes. Overall it was limited to a 200~mm $\times$ 40~mm footprint to account for the maximum range of the translation mask stages on the Dingo beamline. The mask pattern employed was designed to be orthogonal under translation to minimize redundancy in measurements and enable well-conditioned image reconstruction.

\begin{figure}[htb!]
\begin{minipage}{0.77\linewidth}
  \centering
  \scriptsize{(a)}\\
  \includegraphics[width=0.95\linewidth]{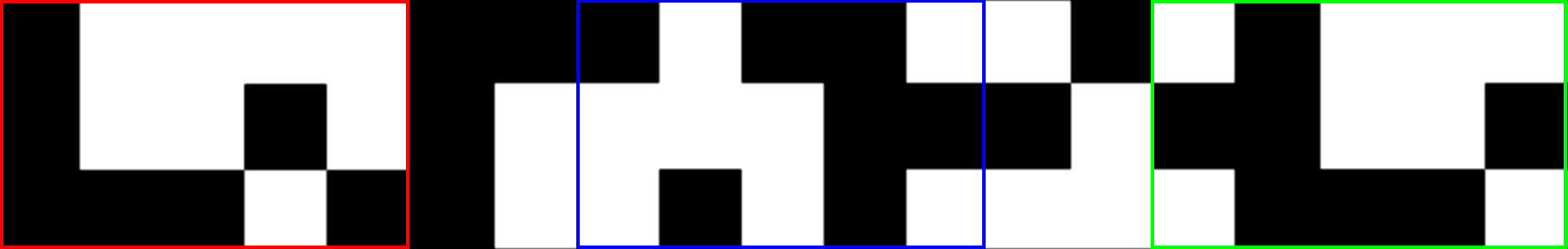}\\
  \scriptsize{(b)}\\
  \includegraphics[width=0.95\linewidth]{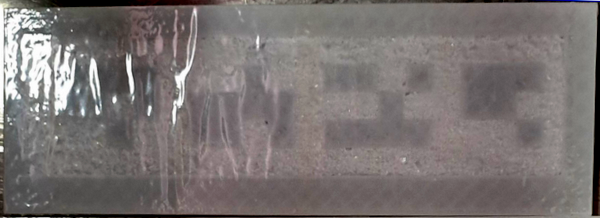}
\end{minipage}%
\begin{minipage}{0.23\linewidth}
  \centering
  \scriptsize{(c)}\\
  \includegraphics[width=0.95\linewidth]{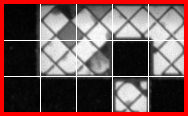}\\
  \includegraphics[width=0.95\linewidth]{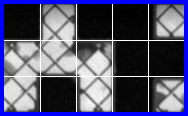}\\
  \includegraphics[width=0.95\linewidth]{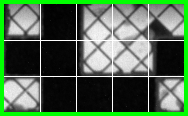}
\end{minipage}
\caption{(a) The ideal $3 \times 19$ pixel mask pattern created by reshaping a cyclic S-matrix. (b) Photograph of the attenuation mask fabricated as a HIPS mold filled with boric acid. (c) Example $3 \times 5$ mask-pixel patterned radiographs at the positions indicated by the red, blue, and green regions in panel (a). Mask-pixel boundaries are indicated by white lines.
\label{fig:maskDesignAndFabrication}}
\end{figure}

Figure \ref{fig:maskDesignAndFabrication} presents the neutron-field-modulating mask pattern developed for our first PG-GI experiments. It was achieved through the reshaping of one row of an S-cyclic matrix, as described in Ref.~\cite{xie2025fast}. Each row of an S-matrix provides a pseudo-random binary codeword in a simplex code \cite{harwit2012hadamard}. The twin-prime method was employed to construct an S-matrix as recommended in Ref.~\cite{xie2025fast} using the primes 3 and 5. This generated a $3 \times 19$ pixel mask pattern with a $3 \times 5$ pixel illumination window [e.g., as outlined by the red, blue, and green boxes in Fig.~\ref{fig:maskDesignAndFabrication}(a)] and 15 mask positions. This mask is orthogonal under horizontal translation and, given 1~cm pixel size, enables imaging of a 3~cm $\times$ 5~cm object through only 15 mask positions and a 140~mm range of horizontal travel. The binary attenuation mask was fabricated as a high-impact polystyrene (HIPS) mold filled with boric acid to 6~mm depth to provide high-absorption regions. The cross hatching patterns seen in the radiographs are the structural supports required in the mold. The closed cells of the mask transmitted approximately 6\% of the neutron intensity measured through the open cells.
Finally, we deployed our dedicated mask manipulator stage that was designed and constructed at ANSTO, as described in Ref.~\cite{kingston2025neutron}. For these experiments only the coarse stage, {\it xghost}, that translates the whole assembly into and out of the neutron beam, was utilized. 

\subsubsection{Sample stage} We used the existing sample stage on the Dingo beamline. It is a two-element stage with four degrees of freedom (three translations and the rotary stage for alignment/tomography) composed of: 1) a coarse-resolution x-y-z high-weight-capacity translation stage (200 kg capacity), and 2) a high-accuracy rotation stage (40 kg capacity). Through the combination of these two stages, we are able to align any sample, and potentially undertake its imaging, to within a sub 100 micron spatial and 0.001$^\circ$ angular resolution for PG-GI. Whilst not originally intended for PG-GI, Dingo's two-element sample stage is more than sufficient for the first iteration of our instrument and potential planned versions to improve performance (see Sec.~\ref{sec:discussion} for further details). 

\subsubsection{Neutron radiography detector} We deployed the existing neutron radiography detector on the Dingo beamline. It consisted of a gadolinium oxysulfide (Gadox, Gd$_2$O$_2$S) scintillation screen of thickness 50 $\mu$m, a mirror, and a ZWO ASI2600MM PRO Cooled camera (placed out of the neutron beam). The camera uses a back-illuminated 16-bit CMOS sensor with a $4176 \times 6248$ pixel array, and the CMOS sensor was coupled with a Carl Zeiss 100~mm fixed focal length lens to achieve an effective pixel size of 15.6 $\mu$m. We positioned the neutron radiography detector $L=9.8$m from the $d=19.8$~mm diameter pin-hole at the exit of the reactor pool, resulting in a beam divergence \cite{Treimer2009} of $\Theta = d/L= 1/495$. 

\subsubsection{Collimated prompt-gamma-ray radiation detector} Our collimated prompt-gamma-ray radiation detector in the PG-GI instrument was constructed from a high-energy-resolution CLLBC(Ce) SiPM-based gamma-ray detector placed inside a single borehole collimated lead and borated-polyethylene enclosure. The detector was constructed from a 1-inch encapsulated cerium-doped cesium lithium lanthanum bromochloride ($\text{Cs}_2 \text{LiLaBr}_{4.8} \text{Cl}_{1.2}:\text{Ce}$), or CLLBC(Ce), crystal from RMD Inc., coupled to a $4 \times 4$ silicon photomultiplier (SiPM) array of a Bridgeport Instruments SiPM-3000 with a 1~mm thick EJ-560 optical pad. Full details of this CLLBC(Ce) SiPM-based gamma-ray detector, its calibration procedure, and performance are given in Ref.~\cite{miller2024material}. 

The gamma-ray detector was placed inside a cylindrical lead enclosure with 15~mm wall thickness, 200~mm outer diameter, and 300~mm length. It was centered behind a nominally 30~mm thick lead cap with a single 10~mm diameter borehole collimator opening. The center of this collimated prompt gamma-ray radiation detector field of view was then oriented at 90 degrees to the neutron beam path and 650~mm away from the sample stage, as shown in Fig.~\ref{fig:EXPdetail}. An additional 50~mm of both lead and borated-polyethylene shielding was then placed around the collimated prompt gamma-ray detector to minimize the impact of background and scattered radiation on measured prompt gamma-ray spectra.

\subsection{Experimental method}
\label{sec:experimentMethod}
The PG-GI experimental workflow is composed of three phases: 1) setup: neutron beam shaping, open-beam and dark-current images, and mask placement, 2) calibration: characterization of background gamma spectra, 3) execution: simultaneous mask-and-sample neutron radiography, and gamma-spectra measurement.  Below we detail each phase in turn.

\subsubsection{Setup: Neutron beam shaping, open-beam and dark-current images, and mask placement}
\label{sec:experimentMethod-i}
The Dingo beamline was set to the ``high-intensity'' mode with the selector wheel positioned to provide a 10~cm $\times$ 10~cm beam at the neutron detector plane. Vertical and horizontal beam slits were positioned to further restrict the field of view to 3~cm $\times$ 6~cm. A set of dark current (closed shutter, $D$) and open beam (shutter open, $\Phi_o + D$) radiographs was recorded. The leading edge of the neutron attenuation mask was aligned to the left edge of our imaging field of view.

\subsubsection{Calibration: Characterization of background gamma spectra}
\label{sec:experimentMethod-ii}
The shutter of the Dingo beamline was opened and the mask was irradiated in sequence for 1800 seconds at each of the 15 mask positions to measure the background gamma-ray energy spectra. These measured gamma-ray spectra captured both the prompt-gamma-ray signals from within the mask and throughout the Dingo beamline, and was critical to determining that there was minimal buildup of background gamma-ray signal due to activation within the mask/room during PG-GI with the Dingo instrument. Furthermore, this enabled us to determine that the background gamma-ray energy spectra signal was directly dependent on the fraction of the mask in the neutron-illumination field of view. Therefore we determined it was best to set the general background for all prompt-gamma-ray spectra measurements to be the scaled average background gamma-ray signal for all mask positions.

\subsubsection{Execution: Simultaneous mask-and-sample neutron radiography and gamma-spectra measurement}
\label{sec:experimentMethod-iii}
We apply a similar methodology from our past XRF-GI work \cite{Manni2023synchrotron-based}. Assuming that the minimum transmission through the sample is non-zero, we are able to obtain the mask radiographs, sample neutron radiographs, and prompt gamma-ray spectra measurements from a series of 1800 s irradiations of all mask positions. Here, the radiography detector measures $\Phi_o(x,y) \cdot T(x,y) \cdot M_k(x,y)$ where $\Phi_o(x,y)$ is the incident neutron beam intensity, $T(x,y)$ is the object transmission, $M_k(x,y)$ is the mask transmission at position $k$, and $(x,y)$ denotes Cartesian detector-plane coordinates. In parallel, the collimated prompt-gamma-ray radiation detector measures gamma-ray emissions from within the sample when illuminated with the mask pattern at position $k$. 

The approach has three main advantages over separate mask and mask-and-sample runs: i) the mask positions are correct, not affected by thermal expansion of components and not requiring repeatable manipulator-stage positioning, ii) any variation in beam intensity between mask positions will be captured in the radiographs, not requiring stable or repeatable beam flux, and iii) the average sample transmission image extracted can be used as prior knowledge in the PG-GI image reconstruction process.

\section{Prompt-Gamma Ghost-Image Reconstruction}
\label{sec:PGGI-image-recon-and-analysis}

We model the PG-GI experiments as follows. Let $I^Z(x,y)$ denote the
mass distribution
for element $Z$ within the target object, then define the $k^{\mathrm{th}}$ illumination pattern as
\begin{equation}
A_k(x,y) = \Phi_o(x,y) \cdot M_k(x,y) 
\end{equation}
for $k \in [0,K)$. The corresponding $k^{\mathrm{th}}$ bucket value for a given element, $B^Z_k$, is
\begin{equation}\label{eq:pggibucketel}
    B^Z_{k} = \sum_{x}\sum_{y}A_{k}(x,y)P^Z(x,y)I^Z(x,y).
\end{equation}
We use $B^Z_k$ here to be proportional to the total prompt gamma-ray emission by an element from within the target object, as opposed to $B^Z_{k,n}$ which is related to the emission by element $Z$ at characteristic energy $E_n$; note that there may be $N \ge 1$ characteristic peaks for a given element.
$P^Z(x,y)$ is a vector of correction factors adjusting the probability of gamma-ray production, propagation, and detection. $P^Z$ evaluated at gamma energy $E_n$ is written $P^Z_{E_n}$; its components are detailed in Sec. \ref{sec:P^Z}. It describes the effects of: (i) neutron self-shielding \footnote{Neutron self-shielding is the reduction in neutron flux within a sample due to the absorption and scattering of incident neutrons by the sample itself.}, as well as (ii) gamma-ray self-absorption \footnote{Gamma-ray self-absorption is the attenuation of prompt gamma rays as they travel through the sample towards the detector.}, and (iii) detector solid angle, on gamma-ray propagation from transverse position $(x,y)$ to the detector.

Classical ghost imaging, as performed here, computes the image of the prompt-gamma emission by element $Z$, namely $I^Z(x,y)$, given (i) the set of $K$ illumination patterns, $A_k(x,y)$, that can be thought of as basis functions, along with (ii) the corresponding bucket values, $B^Z_k$, that can be thought of as the coefficients for each basis function. Before this image reconstruction operation can be implemented for PG-GI, we must first preprocess the measured data to extract the set of $A_k(x,y)$ and $B^Z_k$ values.  Accordingly, the remainder of this section is split into two parts, devoted to data preprocessing (Sec.~\ref{sec:preprocessing}) and image reconstruction (Sec.~\ref{sec:PGGI-image-recon}).

\subsection{Data Preprocessing}
\label{sec:preprocessing}

From the PG-GI experiments (described in Sec.~\ref{sec:experimentMethod-iii}) we record a set of sample-and-mask radiographs and corresponding prompt-gamma spectra. Here we describe how to extract the illumination patterns, $A_k(x,y)$, from the sample-and-mask radiographs, and the bucket values, $B^Z_k$, for each element from the relevant prompt-gamma spectra peaks.

\subsubsection{Extracting illumination patterns, $A_k(x,y)$}
\label{sec:extractMask}

Post irradiation the average sample image and individual mask images are extracted from the set of mask-and-sample transmission images \cite{Manni2023synchrotron-based}. Given the intensity of the open beam (or flatfield), $\Phi_o(x,y)$, we can consider the neutron radiographs recorded, $\Phi_k(x,y)$, during sample illumination for each mask position, $k$, as 
\begin{equation}
    \Phi_k(x,y) = \Phi_o(x,y) \cdot T(x,y) \cdot M_k(x,y).
\end{equation}
Here $M_k(x,y)$ is the mask transmission at position $k$, and $T(x,y)$ is the sample transmission image. We can extract an estimate of the sample-only radiograph, namely 
\begin{equation}
S(x,y) = \Phi_o(x,y) \cdot T(x,y),     
\end{equation}
by selecting the maximum transmission mask position for each pixel, i.e.,
\begin{equation}
    \hat{S}(x,y) = \Phi_\mathrm{max}(x,y) = \max_k \Phi_k(x,y).
\end{equation}
This can be interpreted as 
\begin{equation}
\Phi_\mathrm{max}(x,y) = \Phi_o(x,y) \cdot T(x,y) \cdot M_\mathrm{max}(x,y), 
\end{equation}
where 
\begin{equation}
M_\mathrm{max}(x,y) = \max_k M_k(x,y). 
\end{equation}
For a binary pattern as used here, $M_\mathrm{max}$ can be considered a constant across the image, i.e., 
\begin{equation}
\max_k M_k(x,y) = \eta \quad \forall~x,y. 
\end{equation}
The constant $\eta$ was set separately for each sample such that $T = 1$ in the open gaps between the support struts of the empty cells, where there is no sample material in the beam. Therefore, we can estimate the sample transmission via 
\begin{equation}
    T(x,y) = \frac{\Phi_\mathrm{max}(x,y)}{\eta \Phi_o(x,y)}.
\end{equation}
The set of $K$ neutron illumination patterns can then be determined as follows:
\begin{equation}
    A_k(x,y) = \Phi_k(x,y) / T(x,y).
\end{equation}
These extracted transmission images of the mask, along with the measured prompt gamma-ray spectra for each mask position, form the input data to our PG-GI image reconstruction approach outlined below. 

\subsubsection{Extracting bucket values, $B^Z_k$}
\label{sec:extractBucketVals}

In PG-GI, the bucket values at each characteristic gamma-ray energy, $E_n$, are obtained by integrating the corresponding photopeaks in the measured gamma-ray spectra, such that
\begin{equation}
B^Z_{k,n} = \sum_x \sum_y A_k(x,y) P^Z_{E_n}(x,y) I^Z(x,y) \propto C_k(E_n),
\end{equation}
where $C_k(E_n)$ is the total number of counts in the photopeak at energy $E_n$ for the spectra measured at mask position $k$. Each element, $Z$, under neutron irradiation has the possibility to emit $N$ different characteristic prompt-gamma ray lines. The expected counts in each characteristic photopeak at energy $E_n$ are given by  \cite{szentmiklosi2023quantitative}
\begin{equation}\label{eq:expectedCounts}
\mathbb{E}[C_k(E_n)] = \frac{N_A}{\mathcal{M}^Z} \sigma_\gamma^Z(E_n) \epsilon(E_n) B^Z_{k,n},
\end{equation}
where $\mathcal{M}^Z$ is the molar mass of element $Z$, $N_A$ is the Avogadro constant, $\sigma^Z_\gamma(E_{n})$ is the gamma-ray production cross-section of element $Z$ at energy $E_n$, $\epsilon(E_{n})$ represents the prompt-gamma detection efficiency at energy $E_n$, and the image $I^Z(x,y)$ we wish to recover is $m^Z(x,y)$, the mass distribution of element $Z$. Note that $\epsilon(E_n)$ is the intrinsic detection efficiency since neutron fluence enters through $A_k$ and detector solid angle through $P^Z_{E_n}$ (both within the definition of $B^Z_{k,n}$). Assuming the propagation factors are approximately the same at all characteristic energies, $P^Z_{E_n}(x,y) \approx P^Z(x,y)$, Eq.~(\ref{eq:expectedCounts}) can be simplified to
\begin{equation}
    \mathbb{E}\left[C_k(E_n)\right] = \frac{N_A}{\mathcal{M}^Z} \sigma_\gamma^Z(E_n) \epsilon(E_n) B_k^Z.
\end{equation}
We can therefore obtain an independent estimate of $B^Z_k$ at each spectral line, $E_n$, as follows \cite{szentmiklosi2023quantitative}:
\begin{equation}
  \hat{B}_{k,n}^Z = \frac{\mathcal{M}^Z}{N_A}\,\frac{C_k(E_n)}{\sigma_\gamma(E_n)\,\epsilon(E_n)} .
\end{equation}
The $N$ estimates can then be combined by their inverse-variance weighted mean, i.e.,
\begin{equation}\label{eq:invVarWeight}
  \hat{B}_k^Z = \frac{\sum_n w_{k,n}\,\hat{B}_{k,n}^Z}{\sum_n w_{k,n}}, \qquad
  w_{k,n} = \frac{\left[\sigma_\gamma(E_n)\,\epsilon(E_n)\right]^2}{\operatorname{Var} C_k(E_n)},
\end{equation}
with $\operatorname{Var} C_k(E_n)$ being obtained from the Fisher information \cite{BarrettMyersBook} of the photopeak fit.
The gamma-ray production cross-sections can be obtained from the International Atomic Energy Agency (IAEA) neutron-induced prompt gamma-ray database \cite{international2007database}. In the ideal case $\epsilon(E)$ can be estimated as
\begin{equation}\label{eq:detectoreff}
    \epsilon(E) = 1- e^{-\mu(E)\langle l \rangle},
\end{equation}
where $\mu(E)$ is the total linear attenuation coefficient of the characteristic prompt-gamma ray with energy $E$ in the scintillator crystal of the detector and $\langle l \rangle$ is the mean path-length through the crystal.

\subsubsection{Specific adaptations adopted for PG-GI on the Dingo beamline}
\label{sec:dingoSpecificAnalysis}



As outlined in Sec.~\ref{sec:instrument}, our PG-GI instrument employed a collimated 1 inch CLLBC(Ce) SiPM-based gamma-ray detector to measure the gamma spectra. This must first be calibrated. It also has a modest energy resolution \cite{miller2024material} and requires consideration of i) the broadening of individual element-characteristic prompt gamma-ray photopeaks, and ii) the instance when two or more element-characteristic prompt gamma-ray photopeaks blend into one another due to the energy resolution of the CLLBC(Ce) SiPM-based gamma-ray detector, to give a multiplet.

For calibration, we acquired gamma spectra from several radioactive sources (Co-60, Cs-137, Eu-152, Am-241) before the experiment, and repeated the Cs-137 measurement during and after the set of experiment runs. From the Cs-137 runs it was observed that the detector gain varied by 1.5\% over the experiment. The gamma energy, $E$, was calibrated from the detector channel, $c$, using a quadratic model with a per-run gain factor, $s$, so that
\begin{equation}
    E = q_0 + q_1(s \cdot c) + q_2 (s \cdot c)^2.
\end{equation}
The full-width at half-maximum (FWHM) of photopeaks as a function of energy was modeled as a sum-in-quadrature of contributions due to electronic noise, photoelectron statistics, and an energy-proportional component:
\begin{equation}\label{eq:fwhm}
    [\mathrm{FWHM}(E)]^2 = f_0^2 + (f_1\sqrt{E})^2 + (f_2E)^2.
\end{equation}
Both of these models were fit using lines from the calibration sources as well as from the experiment runs (Cl and H).

Several of the peaks to be fit were multiplets. These were modeled as a single photopeak, $\Psi(E)$, constructed as a sum of Gaussian distributions with centers and relative amplitudes as defined in Ref.~\cite{international2007database}, with a FWHM specified by Eq.~(\ref{eq:fwhm}). $\Psi(E)$ was assigned unit area such that the height, $h$, assigned to fit a spectrum gave the photopeak counts.

The average of the mask-only experiment runs, $\overline{d}(E)$, provided a background signal that includes boron peaks from the beam stop, Gd peaks from the Gadox scintillator of the neutron radiography detector, and H peaks from the mask with Compton edges. The spectra were found to be 89\% a function of neutron flux transmitted through the mask/sample, while 11\% was constant. The background was therefore modeled as
\begin{equation}\label{eq:backgroundScale}
    \beta(E) = \left ( 0.11 + 0.89 \frac{\overline{T}^S}{\overline{T}^M} \right) \overline{d}(E),
\end{equation}
where $\overline{T}^M$ and  $\overline{T}^S$ are the average transmission values of the mask and mask-and-sample radiographs, respectively.

The full spectrum per mask position, $y_k(E)$, used when fitting photopeaks was modeled as
\begin{equation}\label{eqn:photopeakFit}
    y_k(E) = g_0 + g_1E + \beta(E) + G(E) + H(E) + h \Psi(E),
\end{equation}
where $G(E)$ is the Gd 1187~keV peak from the scintillator that affected the Cl 1165~keV peak and $H(E)$ is the H 2223~keV peak which has a Compton edge that affected the Cl 1955~keV peak. The linear component represents the continuum of the sample, mainly Compton scattering of the higher-energy Cl lines, which makes up about 60\% of the counts under the peaks and varies with mask position.

The relative detector efficiency was modeled via
\begin{equation}
\epsilon(E) \propto E^{-0.93}. 
\end{equation}
This power-law relation was found from the Cl photopeaks in experiment runs 1 and 2 (after correcting for Gd line and H Compton edge effects). The ideal model of quantum efficiency alone using Eq.~(\ref{eq:detectoreff}) yields $E^{-0.40}$; we expect this fall-off with respect to energy to be too slow since escape of Compton-scattered photons is not captured in the model. The Eu-152 calibration source yields $E^{-1.04}$; we expect this fall-off to be too fast since the source was physically close to the detector, resulting in a lower mean path-length through the CLLBC scintillator.

After quantifying $B^Z_k$ for each element, and given the corresponding set of patterned illuminations, $A_k$, extracted from the mask-and-sample neutron radiographs, element-specific detected emission maps (as well as relative mass distribution maps given also $P^Z(x,y)$) can be constructed through the ghost-image reconstruction algorithm outlined in the following section.

\subsection{Prompt-gamma ghost-image reconstruction algorithm}\label{sec:PGGI-image-recon}

Here we will first describe the conventional method to construct a ghost image (the ``adjoint method''), then show how this can form the basis for an iterative optimization scheme, known as Landweber iteration, that is both straightforward and robust. This optimization scheme enables the incorporation of priors in future developments.

\subsubsection{Conventional adjoint method}
\label{sec:PGGI-image-recon==adjoint}

Assuming that the illumination patterns are approximately independent (i.e., the mean-corrected set of patterns is close to orthogonal), an estimate of the image of element-specific detected emission maps, $\Pi^Z(x,y)$, can be found through the adjoint of the mean-corrected forward operation (described in Eq.~(\ref{eq:pggibucketel})) \cite{katz2009compressive, kingston2021inherent}:
\begin{equation}\label{eq:PGGIadj-PI}
\hat{\Pi}^Z(x,y) \approx \frac{\sum_k A_k(x,y)(B^Z_k - \langle B^Z \rangle)}{K \cdot \operatorname{Var}_{k,x,y}[A_k(x,y)]}.
\end{equation}
Here $\langle B^Z \rangle$ is the mean bucket value 
\begin{equation}
\langle B^Z \rangle = \frac{1}{K}\sum_k B^Z_k, 
\end{equation}
$\operatorname{Var}_{k,x,y}$ denotes the population variance taken over all illumination patterns and their spatial pixels, and 
\begin{equation}
\hat{\Pi}^Z(x,y) = P^Z(x,y) \cdot \hat{I}^Z(x,y). 
\end{equation}
Given that an estimate of $P^Z(x,y)$ can be established, Eq.~(\ref{eq:PGGIadj-PI}) can be reformulated to provide an estimate of the relative elemental mass distribution of $Z$, $I^Z(x,y)$, as follows:
\begin{equation}\label{eq:PGGIadj-I}
\hat{I}^Z(x,y) \approx \frac{\sum_k A_k(x,y)(B^Z_k - \langle B^Z \rangle)}{K \cdot P^Z(x,y) \cdot K\operatorname{Var}_{k,x,y}[A_k(x,y)]}.
\end{equation}
We expect that an estimate of $P^Z(x,y) = P_S(x,y) \cdot P_D(x,y) \cdot P^Z_\gamma(x,y)$ can be formed from (i) the sample neutron transmission, $T(x,y)$ [where the neutron self-shielding, $P_S$, can be approximated as $(1-T)/-\ln(T)$], (ii) the experiment geometry for detector solid angle, $P_D$, and (iii) the elemental detected emission maps produced, $\Pi^Z(x,y)$, to estimate the gamma self-absorption, $P^Z_\gamma$. Note that the estimate of $P_S$ treats all attenuation as absorption and potentially overestimates self-shielding where scattering dominates [e.g., by hydrogen in polylactic acid (PLA)]. $P^Z_\gamma$ could then be refined iteratively if using a more sophisticated reconstruction scheme, as outlined in the next section.

\subsubsection{Iterative optimization method}
\label{sec:PGGI-image-recon==iterative}

The adjoint method \cite{katz2009compressive} can be improved upon by iterative optimization if there is some redundancy in the set of patterns (i.e., they are not orthogonal), or insufficient measurements are recorded and priors can be leveraged to compensate for missing information. One of the simplest and most robust forms of this is Landweber iteration (gradient descent) \cite{BarrettMyersBook}.

Let us rewrite the forward ghost-imaging measurement process of Eq.~(\ref{eq:pggibucketel}) in matrix form as 
\begin{equation}
B^Z = A(P^Z \odot I^Z) = A\Pi^Z, 
\end{equation}
where $\odot$ is elementwise multiplication (Hadamard product). Here, $\Pi^Z$ represents the element-specific detected emission map, which can be reconstructed directly from the preprocessed measurements. The underlying elemental emission distribution, $I^Z$, can then be estimated by correcting for the gamma-ray propagation effects described by $P^Z$. The adjoint process in Eq.~(\ref{eq:PGGIadj-I}) can then be defined as
\begin{equation}
\hat{I}^Z = P^{Z\circ-1} \odot A^\top (B^Z-\langle B^Z \rangle), 
\end{equation}
where $A^\top$ is the adjoint of the ghost-imaging measurement process and $P^{Z\circ-1}$ is the Hadamard inverse, i.e., 
\begin{equation}
[P^{Z\circ-1}](x,y) = P^Z(x,y)^{-1} = 1/P^Z(x,y).
\end{equation}

A robust image reconstruction process to produce element-specific detected emission maps can be achieved through non-negative preconditioned Landweber iteration (projected gradient descent) using
\begin{equation}\label{eq:PGGIrecon-PI}
    \hat{\Pi}^{Z,j+1} = \left[ \hat{\Pi}^{Z,j} + \alpha \Lambda^{-1} A^\top(B^Z-A(\hat{\Pi}^{Z,j})) \right]_+
\end{equation}
for iteration $j+1$. Here $\alpha$ is the relaxation parameter (step size or learning rate), $\Lambda = \mathrm{diag}(A^\top A)$ and $[\cdot]_+ = \max(\cdot,0)$ is the component-wise projection onto $\mathbb{R}^n_+$. The Landweber update is $A^\top(B^Z-A\hat{\Pi}^{Z,j})$, the Jacobi preconditioner is $\Lambda^{-1}$, and $[\cdot]_+$ applies the non-negativity constraint. The data-consistency part of the algorithm is finding the solution that minimizes the squared residual, i.e.,
\begin{equation}\label{eq:PGGIleastSquare}
    \hat{\Pi}^Z = \arg\min_{\Pi^Z\ge0} || B^Z - A(\Pi^Z)||^2_2.
\end{equation}
This corresponds to the maximum likelihood solution assuming Gaussian noise with a uniform standard deviation. This is a reasonable assumption when measuring a Poisson distribution with a sufficiently large mean, $\langle B^Z \rangle$, and relatively small variation in the expected counts between bucket measurements. An estimate of the relative elemental mass distribution can then be obtained as $\hat{I}^Z = P^{Z\circ-1}\odot\hat{\Pi}^Z$.

Rather than dividing by $P^Z$ after reconstruction, the propagation effects can instead be incorporated into the measurement model itself. Given an estimate of $P^Z(x,y)$, we define element-specific effective illumination patterns via
\begin{equation}
A^Z_k(x,y) = A_k(x,y)\,P^Z(x,y),
\end{equation}
i.e., $A^Z = A\,\mathrm{diag}(P^Z)$, so that Eq.~(\ref{eq:pggibucketel}) becomes a linear model in the elemental distribution, namely
\begin{equation}
B^Z = A^Z I^Z.
\end{equation}
The same non-negative preconditioned Landweber scheme can then be applied directly to $I^Z$ using
\begin{equation}\label{eq:PGGIrecon-I}
    \hat{I}^{Z,j+1} = \left[ \hat{I}^{Z,j} + \alpha \left(\Lambda^Z\right)^{-1} A^{Z\top}\left(B^Z-A^Z\hat{I}^{Z,j}\right) \right]_+,
\end{equation}
where $\Lambda^Z = \mathrm{diag}(A^{Z\top}A^Z)$. A sensible stopping criterion for this scheme is the Morozov discrepancy principle \cite{Bonesky_2009}, i.e., once the residual lies within the variance of measurements \cite{KressBook}. Stronger priors than non-negativity can be assumed, such as sparsity in some transform domain (compressed sensing, e.g., Ref.~\cite{Manni2023synchrotron-based}). We also envisage that knowledge of the object structure obtained from neutron radiography will provide a strong prior on $I^Z$, for example through structure-guided total-variation minimization \cite{ehrhardt2016multicontrast} or the deep-learning method developed in Ref.~\cite{Jizhou2023nanoscale}. A potential advantage of the direct formulation above is that the data-consistency term and any constraints or regularization act on $I^Z$ itself, rather than on $\Pi^Z$.

\section{Prompt-gamma emission ghost imaging results on the Dingo beamline}
\label{sec:results}

We have now established the instrument requirements for PG-GI, the experimental method to collect the sample-and-mask radiographs and gamma spectra, the data preprocessing steps to extract the illumination patterns and the corresponding per-element bucket values, and the iterative optimization algorithm to construct the elemental distributions. Here we demonstrate the application of this process at the Dingo beamline. First we describe the two test patterns or samples designed for the proof of concept (Sec.~\ref{sec:testPattern}).  We then detail the recorded experimental data (Sec.~\ref{sec:expDataRecorded}), the data preprocessing used to extract illumination
patterns and per-element bucket values (Sec.~\ref{sec:dataPreprocessing}), the method for estimating the propagation correction factors (Sec.~\ref{sec:P^Z}), the PG-GI of element discrimination and
concentration (Sec.~\ref{sec:giRecon}), and the PG-GI performance analysis (Sec.~\ref{sec:performanceAnalysis}).

\subsection{Test pattern (or sample) design}
\label{sec:testPattern}

\begin{figure}[h!]
\begin{minipage}{0.5\linewidth}
  \centering
  \scriptsize{(a)}\\
  \includegraphics[width=0.95\linewidth]{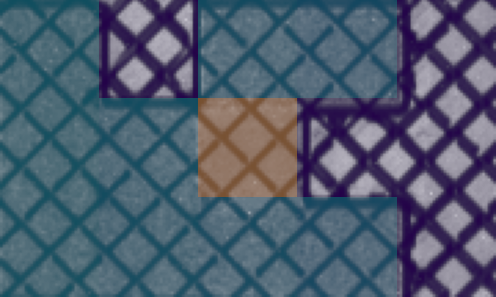}
\end{minipage}%
\begin{minipage}{0.5\linewidth}
  \centering
  \scriptsize{(b)}\\
  \includegraphics[width=0.95\linewidth]{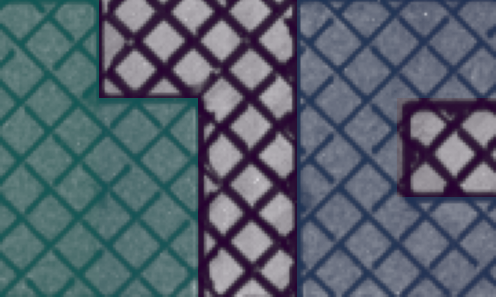}
\end{minipage}
\caption{Radiographs of the 3~cm $\times$ 5~cm test patterns: (a) sample 1 (element discrimination) and (b) sample 2 (concentration sensitivity) overlaid with Cl (green/blue) and Ti labels (orange). The cross-hatch pattern is the PLA struts required for structural integrity of the PLA mold.
\label{fig:testPatternObjective}}
\end{figure}

Two test-pattern samples
were constructed and imaged with our Dingo beamline PG-GI instrument to explore its performance in (i) elemental discrimination and (ii) elemental concentration sensitivity. Both test samples were fabricated using polylactic acid (PLA) 3D printing to obtain their general support structure (or mold). The elemental discrimination test sample utilized a single 1~cm$^3$ titanium block (density $\rho$ = 4.51 g/cm$^{3}$) placed in a densely packed rock salt (NaCl, $\rho$=1.2 g/cm$^{3}$) bulk (1~cm depth) -- see the labeled radiograph in Fig.~\ref{fig:testPatternObjective}(a). The elemental concentration sensitivity sample was composed of two regions with packed rock salt (NaCl) densities of $\rho$ = 1.2 g/cm$^{3}$ on the left and $\rho$ = 0.744 g/cm$^{3}$ on the right -- see the labeled radiograph in Fig.~\ref{fig:testPatternObjective}(b). Chlorine (Cl) and titanium (Ti) were selected as the two target elements of interest. Table \ref{tab:pggibucket} outlines the four target neutron-induced prompt gamma-ray energy-bucket details for the PG-GI radiographic image reconstruction for these two elements of interest.

\begin{table}
    \centering
    \resizebox{0.5\textwidth}{!}{\begin{tabular}{cccc}
    \hline
       \textbf{Element}  & \textbf{Prompt Gamma-}  & \textbf{Energy Range $(B^Z_{k,n})$} & \textbf{Total Cross-} \\
                         & \textbf{Ray [MeV]} &   \textbf{$E_n\pm E_w$ [MeV]} & \textbf{Section $(\sigma^Z_\gamma(E_n;E_w))$ (b)} \\
    \hline
    \hline
    \rowcolor{lightgray}\textbf{Cl}        &  0.786     & 0.787$\pm$0.047           & 8.84   \\
                                  &  0.788     &                           &              \\                                 
    \rowcolor{lightgray}\textbf{Cl}        &  1.131     & 1.165$\pm$0.070           & 10.45   \\
                                  &  1.163     &                           &              \\
                                  &  1.165     &                           &              \\ 
                                  &  1.171     &                           &              \\ 
    \rowcolor{lightgray}\textbf{Cl}        &  1.937     & 1.955$\pm$0.12           & 10.84   \\
                                  &  1.951     &                           &              \\
                                  &  1.959     &                           &              \\ 
                                  &  1.975     &                           &              \\  
                                  &  1.981     &                           &              \\ 
    \hline
	\rowcolor{lightgray}{Ti}         &  1.382      & 1.382$\pm$0.083      & 5.18    \\
    
    \end{tabular}}
    \caption{Chlorine (Cl) and titanium (Ti) prompt gamma-ray energy-bucket details for the PG-GI radiographic image reconstruction for these two elements of interest. Chlorine energy-bucket total cross-sections were calculated summing the values reported within $E_n \pm E_w$ for Cl in the International Atomic Energy Agency (IAEA) neutron-induced prompt gamma-ray database \cite{international2007database}.}
    \label{tab:pggibucket}
\end{table}

\subsection{Experimental data recorded}
\label{sec:expDataRecorded}

\begin{figure}[h!]
\begin{minipage}{0.33\linewidth}
  \centering
  \scriptsize{(a-i)}\\
  \includegraphics[width=0.9\linewidth]{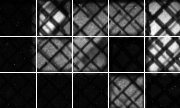}\\
  \scriptsize{(a-ii)}\\
  \includegraphics[width=0.9\linewidth]{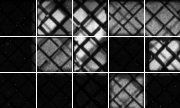}
\end{minipage}%
\begin{minipage}{0.33\linewidth}
  \centering
  \scriptsize{(b-i)}\\
  \includegraphics[width=0.9\linewidth]{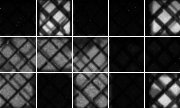}\\
  \scriptsize{(b-ii)}\\
  \includegraphics[width=0.9\linewidth]{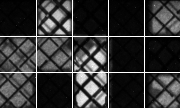}
\end{minipage}%
\begin{minipage}{0.33\linewidth}
  \centering
  \scriptsize{(c-i)}\\
  \includegraphics[width=0.9\linewidth]{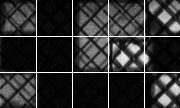}\\
  \scriptsize{(c-ii)}\\
  \includegraphics[width=0.9\linewidth]{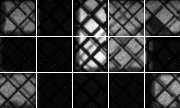}
\end{minipage}
\caption{Example mask-and-sample neutron radiographs recorded at three different horizontal mask positions: (a) $x = 0$~cm, (b) $x = 7$~cm, and (c) $x = 14$~cm; (i) mask pattern and elemental discrimination sample, (ii) mask pattern and elemental concentration sensitivity sample. The white lines indicate mask-pixel boundaries.
\label{fig:exampleMaskRadiographs}}
\end{figure}

Each test sample was imaged using the experimental method outlined in Sec.~\ref{sec:experimentMethod-iii}. Figure~\ref{fig:exampleMaskRadiographs} presents three example mask-and-sample neutron radiographs recorded during the PG-GI experiments for each of the elemental discrimination (row i) and elemental concentration sensitivity test samples (row ii). The three positions match the red, blue, and green mask patterns highlighted in Fig. \ref{fig:maskDesignAndFabrication}(a). Here it can be seen that two sets of cross-hatched background structures are present in all six radiographs. These are the support structures for the 3D prints from which both the mask and test objects were constructed. In addition, we observe two other physical phenomena: 1) using neutron radiography alone, it is very difficult to discriminate the Ti block from NaCl in the elemental discrimination test sample, and 2) there is some misalignment between the mask-sample feature edges.

\begin{figure*}
 \centering
 \includegraphics[width=\linewidth]{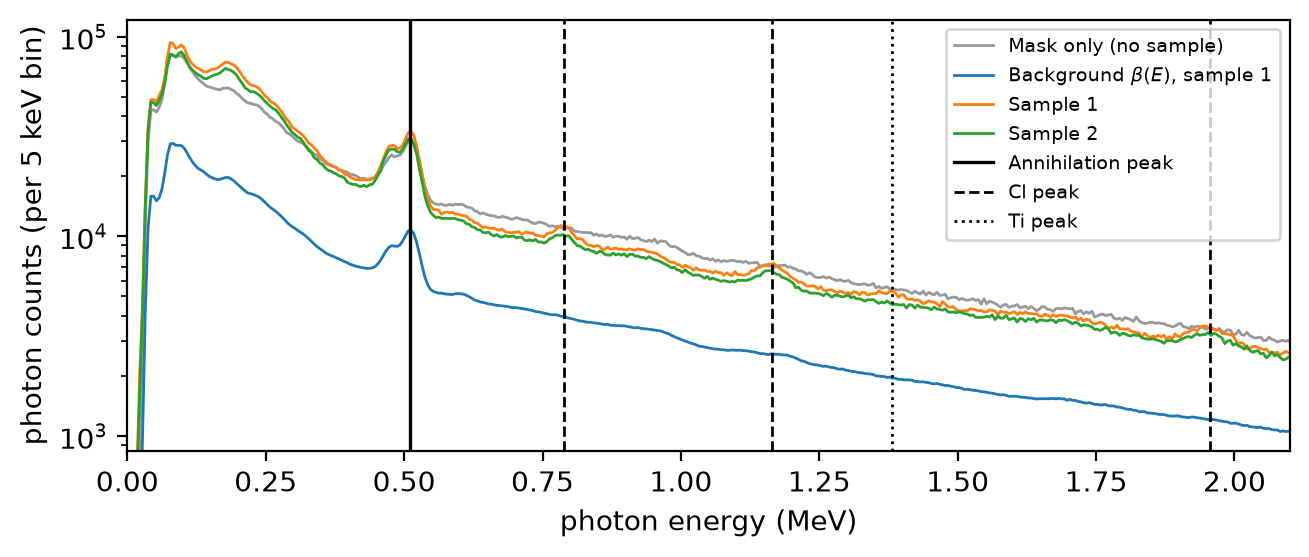}
\caption{Example gamma spectra for sample 1, sample 2, and no sample (mask only) for the first mask position. The estimated contribution from background radiation for sample 1 has also been included. Relevant gamma peaks have been annotated; the apparent peaks at 900~keV and 1.7~MeV are likely Compton edges of higher-energy lines.
\label{fig:spectra}}
\end{figure*}

The gamma spectra recorded for mask position 1, for sample 1, sample 2, and no sample (mask only) are presented in Fig.~\ref{fig:spectra}. These measurements correspond to the mask-and-sample images recorded in Figs.~\ref{fig:exampleMaskRadiographs}(a-i), \ref{fig:exampleMaskRadiographs}(a-ii), and \ref{fig:extractedMaskRadiographs}(a-ii). A scaled background gamma signal is also included for reference. This background, $\beta(E)$, was based on the average over all mask positions recorded in phase 2 of the experimental method outlined in Sec.~\ref{sec:experimentMethod-ii} and scaled according to Eq.~(\ref{eq:backgroundScale}). The locations of the Cl and Ti peaks analyzed are marked, along with the 511~keV annihilation peak.


\subsection{Data preprocessing to extract illumination patterns and per-element bucket values}\label{sec:dataPreprocessing}

\begin{figure}[h!]
\begin{minipage}{0.5\linewidth}
  \centering
  \scriptsize{(a)}\\
  \includegraphics[width=0.95\linewidth]{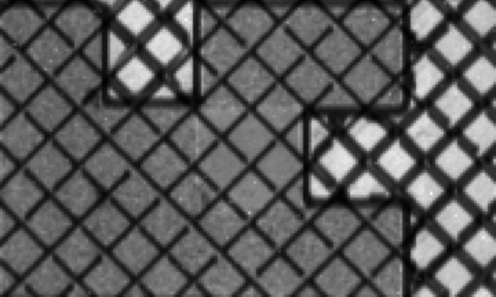}
\end{minipage}%
\begin{minipage}{0.5\linewidth}
  \centering
  \scriptsize{(b)}\\
  \includegraphics[width=0.95\linewidth]{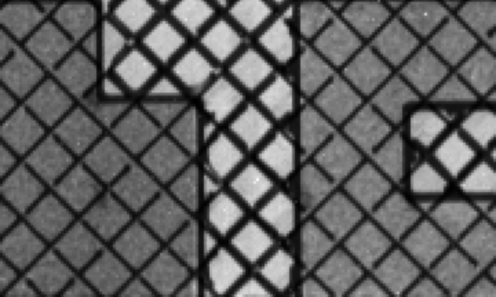}
\end{minipage}
\caption{The 3~cm $\times$ 5~cm test-pattern transmission images extracted from the experimental radiographs as described in the text. (a) Ternary-material discrimination test pattern (sample 1) PLA mold containing NaCl and Ti (central cube). (b) Binary-material sensitivity test pattern (sample 2) PLA mold containing NaCl filled to 100\% (left) and 62\% concentrations (right).
\label{fig:testPatternRadiographs}}
\end{figure}

The sample-and-mask radiographs were processed according to the method outlined in Sec.~\ref{sec:extractMask}. The extracted transmission images of the two test patterns are presented in Fig.~\ref{fig:testPatternRadiographs}. Note that the Ti cube in the center of sample 1 has a transmission level that is very similar to the surrounding NaCl regions; it can be distinguished by texture. The variation in transmission due to different concentrations of NaCl on the left and right can be observed in sample 2.

\begin{figure}[h!]
\begin{minipage}{0.33\linewidth}
  \centering
  \scriptsize{(a-i)}\\
  \includegraphics[width=0.95\linewidth]{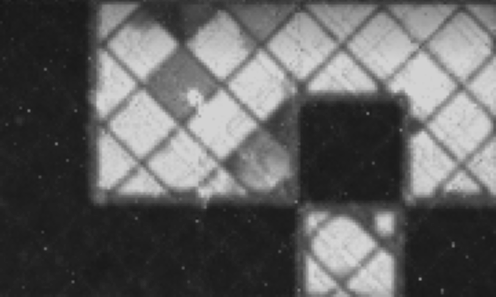}\\
  \scriptsize{(a-ii)}\\
  \includegraphics[width=0.95\linewidth]{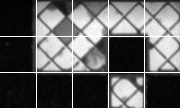}\\
  \scriptsize{(a-iii)}\\
  \includegraphics[width=0.95\linewidth]{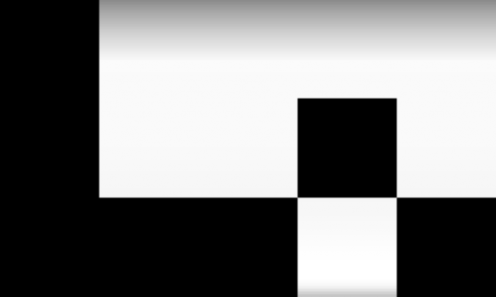}
\end{minipage}%
\begin{minipage}{0.33\linewidth}
  \centering
  \scriptsize{(b-i)}\\
  \includegraphics[width=0.95\linewidth]{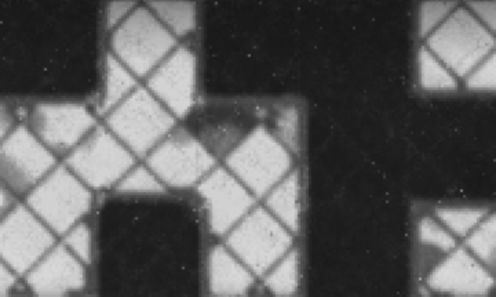}\\
  \scriptsize{(b-ii)}\\
  \includegraphics[width=0.95\linewidth]{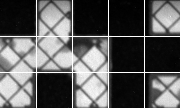}\\
  \scriptsize{(b-iii)}\\
  \includegraphics[width=0.95\linewidth]{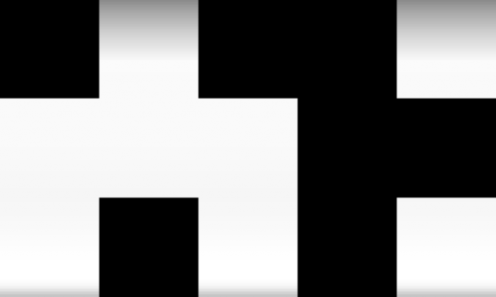}
\end{minipage}%
\begin{minipage}{0.33\linewidth}
  \centering
  \scriptsize{(c-i)}\\
  \includegraphics[width=0.95\linewidth]{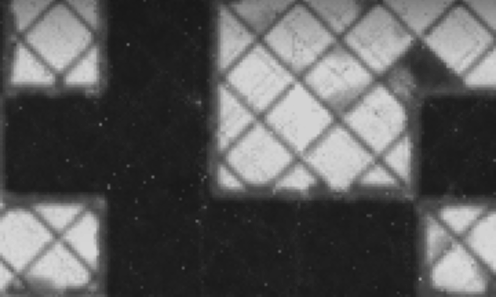}\\
  \scriptsize{(c-ii)}\\
  \includegraphics[width=0.95\linewidth]{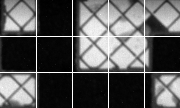}\\
  \scriptsize{(c-iii)}\\
  \includegraphics[width=0.95\linewidth]{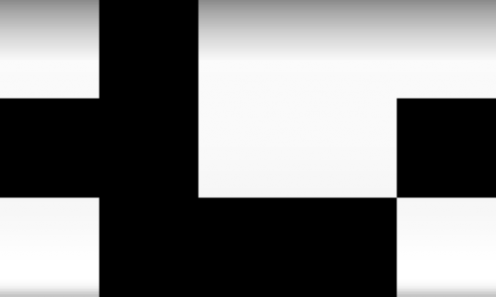}
\end{minipage}
\caption{The 3~cm $\times$ 5~cm patterned illuminations (i) extracted from the experimental radiographs as described in the text, compared with both (ii) direct radiographs, and (iii) ideal radiographs, at three different horizontal mask positions: (a) $x = 0$~cm, (b) $x = 7$~cm, and (c) $x = 14$~cm. White lines indicate mask-pixel boundaries in (ii).
\label{fig:extractedMaskRadiographs}}
\end{figure}

Some examples of the resulting patterned illuminations extracted by this process are shown in row i of Fig.~\ref{fig:extractedMaskRadiographs}. These have been presented along with the actual mask radiographs recorded in Sec.~\ref{sec:experimentMethod-ii} for comparison in row ii. Ideal patterns (given the open beam profile, $\Phi_o$) have also been included in row iii.

\begin{figure*}
 \centering
 \includegraphics[width=\linewidth]{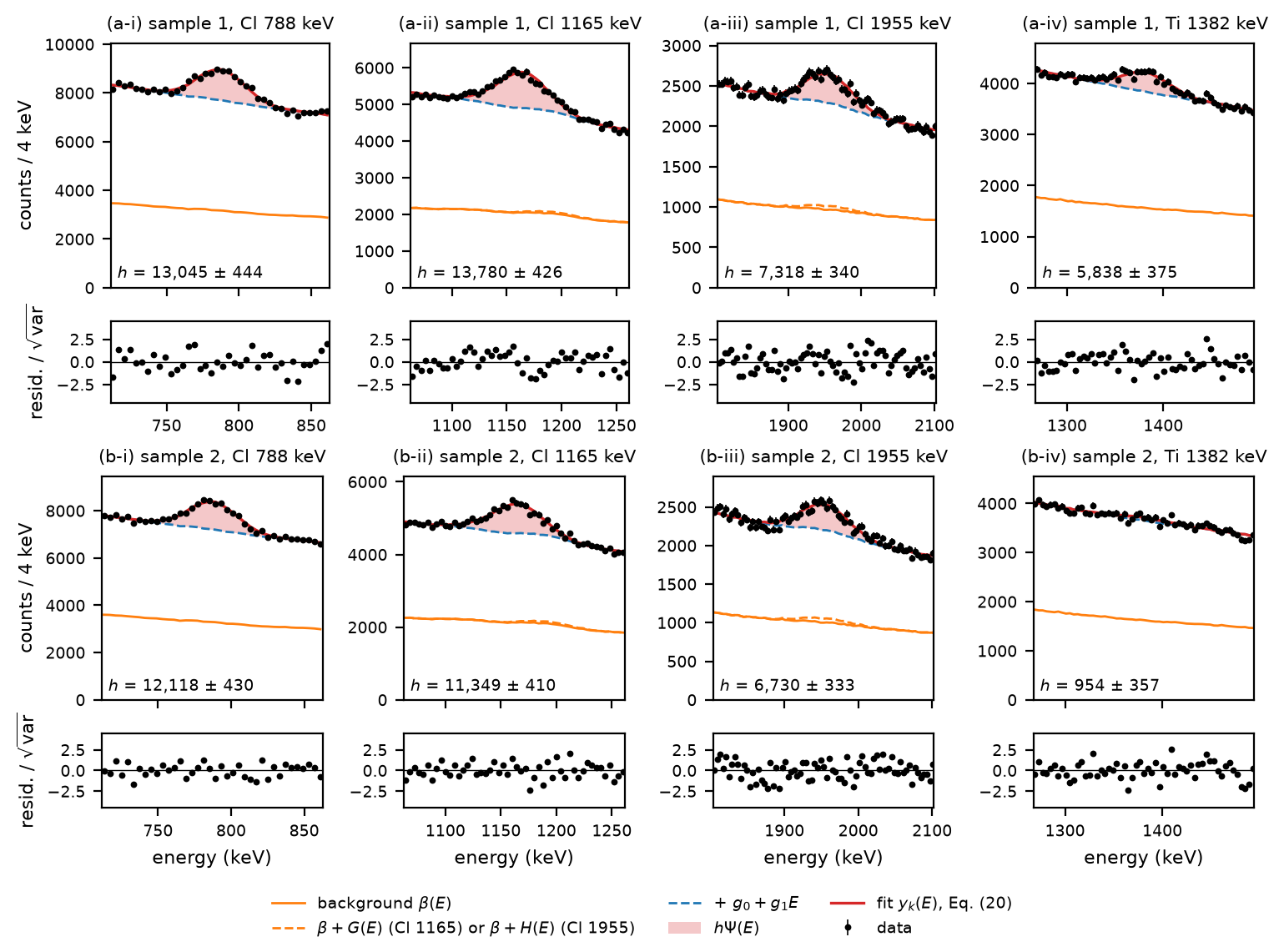}
\caption{Example results to demonstrate the fitting process described in Sec.~\ref{sec:dingoSpecificAnalysis}. The model of Eq.~(\ref{eqn:photopeakFit}) has been fitted to the Cl and Ti multiplets of the gamma spectra for sample 1 and sample 2 for the sixth mask position.
\label{fig:spectraFits}}
\end{figure*}

To extract the per-element PG-GI bucket values, the photopeak counts in the gamma spectra for the Ti peak of sample 1 and the 3 multiplet Cl peaks for both samples 1 and 2 were first estimated using the method described in Sec. \ref{sec:dingoSpecificAnalysis}, i.e., Eq.~(\ref{eqn:photopeakFit}). Figure \ref{fig:spectraFits} shows the result of the fitting process for the four photopeaks for both samples 1 and 2. The bucket values were then determined for Ti and Cl according to the description in Sec.~\ref{sec:extractBucketVals}. 

\subsection{Estimating the propagation correction factors}
\label{sec:P^Z}

\begin{figure*}
    \centering
    \includegraphics[width=\linewidth]{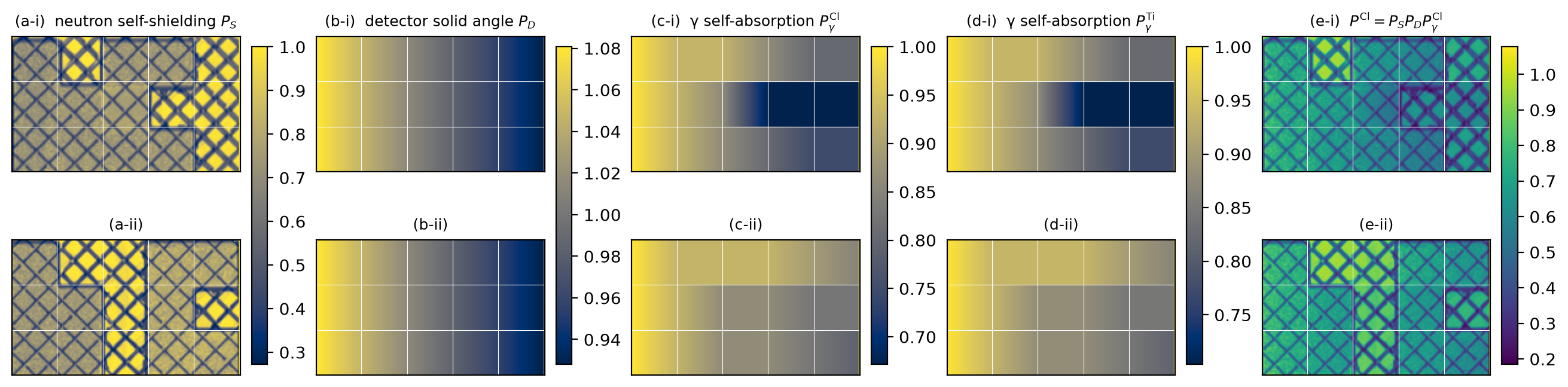}
    \caption{Correction vectors for sample 1 (row i) and sample 2 (row ii) estimating relative probabilities of (a) gamma ray production (neutron self-shielding, $P_S$), (b) gamma ray detection (detector solid angle, $P_D$), and propagation (gamma ray self-absorption, $P^Z_\gamma$) for (c) Cl gamma rays, and (d) Ti gamma rays. Panel (e) is the overall resulting correction vector, $P^Z$.}
    \label{fig:P^Z}
\end{figure*}

Before moving to the PG-GI reconstruction, we determine estimates for the correction vector, $P^Z$, that accounts for neutron self-shielding ($P_S$), detector solid angle ($P_D$), and gamma-ray self-absorption ($P^Z_\gamma$), i.e.,
\begin{equation}
    P^Z(x,y) = P_S(x,y) \cdot P_D(x,y) \cdot P^Z_\gamma(x,y).
\end{equation}
The neutron self-shielding is estimated from the sample transmission, $T(x,y)$, as specified in Sec.~\ref{sec:PGGI-image-recon==adjoint}. The detector solid-angle calculations for $P_D(x,y)$ are purely based on experiment geometry. For gamma-ray self-absorption, $P^Z_\gamma(x,y)$, here we have determined this from the ideal object made of NaCl and Ti. Developing methods to estimate this during iteration is left for future work. Figure \ref{fig:P^Z} shows the set of correction vectors estimated, along with the overall correction, $P^Z(x,y)$, for both sample 1 and sample 2.

\subsection{PG-GI of element discrimination and concentration}
\label{sec:giRecon}

Having performed the preprocessing to obtain the illumination patterns and corresponding bucket values, as well as estimating the propagation correction factors, we can now proceed to reconstruct the elemental mappings through PG-GI.

\begin{figure}[h!]
\includegraphics[width=0.95\linewidth]{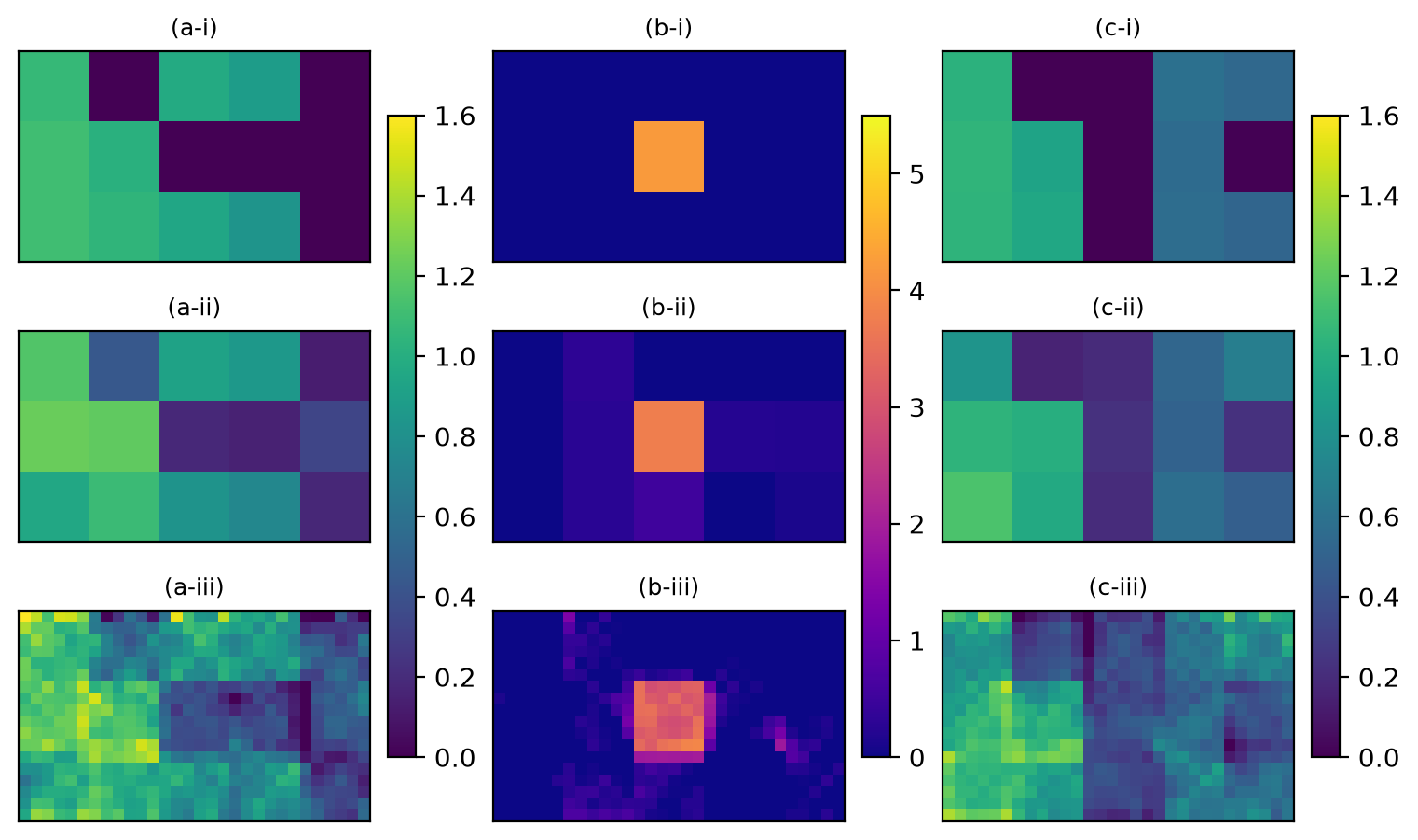}\\
\caption{The ideal (row i) and PG-GI reconstructed (rows ii-iii) detected emission maps, $\Pi^Z(x,y)$, for (a) Cl in sample 1, (b) Ti in sample 1, and (c) Cl in sample 2. Rows i-ii have 10~mm pixel size. Row ii was solved by direct inversion [Eq.~(\ref{eq:directInversion})]. Row iii has 1.7~mm pixel size and was generated through preconditioned Landweber iteration with a non-negativity constraint [Eq.~(\ref{eq:PGGIrecon-PI})].\label{fig:giReconResultsPI}}
\end{figure}

The reconstructed ghost images, $\hat{\Pi}^Z(x,y)$, are presented in row ii of Fig.~\ref{fig:giReconResultsPI} for (a) sample-1 Cl, (b) sample-1 Ti, and (c) sample-2 Cl. Here the reconstructed images have a pixel size of 10~mm, matching the $3 \times 5$ orthogonal S-cyclic mask pattern. With 1~cm pixel size this constitutes a small fully-constrained problem that can be solved directly as follows:
\begin{equation}\label{eq:directInversion}
    \Pi^Z = (A^\top A)^{-1}A^\top  B^Z.
\end{equation}
The ideal elemental distributions scaled by an estimated $P^Z(x,y)$ that incorporates both the relative distance from the gamma detector and gamma-ray self-absorption, to yield predictions of $\Pi^Z(x,y)$, are included in row i of Fig.~\ref{fig:giReconResultsPI} for comparison.

An underconstrained scenario with 1.7~mm pixel size, i.e., $6\times$ zoom, was explored to both demonstrate the preconditioned Landweber iterative methods with a non-negativity constraint, as described in Sec.~\ref{sec:PGGI-image-recon==iterative}, and to investigate the effects of misalignment between the mask patterns and the sample cells. We used the Morozov discrepancy principle \cite{Bonesky_2009, KressBook} as a convergence criterion. Results are presented in row iii of Fig.~\ref{fig:giReconResultsPI}. Note that with 540 unknowns and 15 measurements, this problem is strongly underdetermined: sub-cell structure arises from the measured illumination patterns, not from additional information in the bucket values, and does not represent a resolution gain. We use it only to examine how the mask–sample misalignment appears in the reconstruction.

\begin{figure}[h!]
\includegraphics[width=0.95\linewidth]{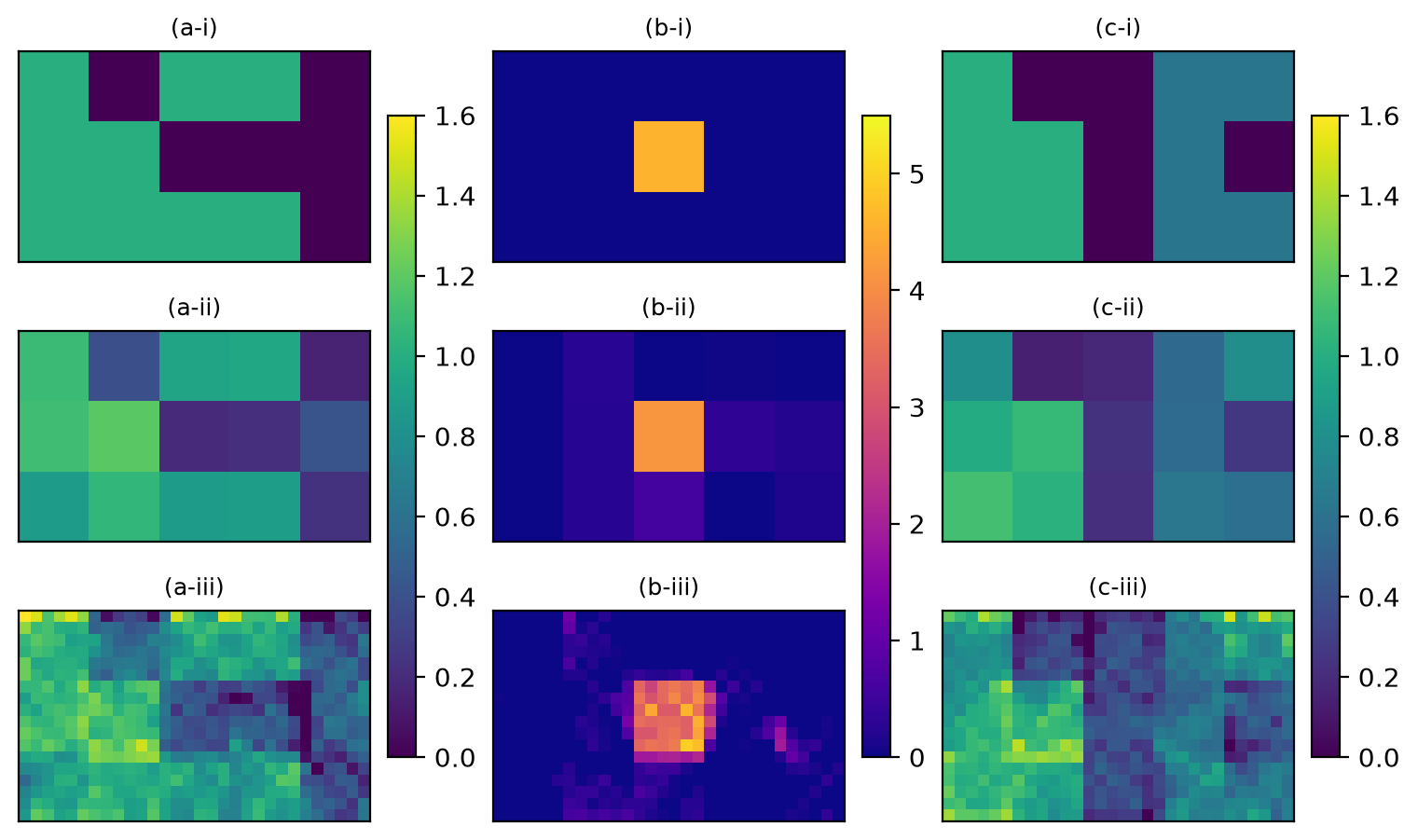}\\
\caption{The ideal (row i) and PG-GI reconstructed (rows ii-iii) relative mass distribution maps, $I^Z(x,y)$, for (a) Cl in sample 1, (b) Ti in sample 1, and (c) Cl in sample 2. Rows i-ii have 10~mm pixel size. Row ii was determined as the $\Pi^Z$ results in Fig.~\ref{fig:giReconResultsPI} corrected by $P^Z(x,y)$. Row iii has 1.7~mm pixel size and was generated through preconditioned Landweber iteration with a non-negativity constraint [Eq.~(\ref{eq:PGGIrecon-I})].\label{fig:giReconResultsI}}
\end{figure}

The detected elemental emission maps with 10~mm pixel size, $\Pi^Z(x,y)$, determined in row ii of Fig. \ref{fig:giReconResultsPI} have been corrected to estimates of relative elemental mass distribution maps, $I^Z(x,y)$, by dividing by the correction vector, $P^Z(x,y)$, as shown in Figs. \ref{fig:P^Z}e-i and \ref{fig:P^Z}e-ii. The resulting images are presented in row ii of Fig. \ref{fig:giReconResultsI}. Relative element mass distribution maps with 1.7~mm pixel size were generated directly through preconditioned Landweber iteration with a non-negativity constraint [Eq.~(\ref{eq:PGGIrecon-I})]. Here we again used the Morozov discrepancy principle as a convergence criterion. Results are presented in row iii of Fig.~\ref{fig:giReconResultsI} with the ideal distribution included for comparison. Note that since $P^Z_\gamma$ was computed from the fabricated object, the corrected maps $I^Z$ (Fig.~\ref{fig:giReconResultsI}) are not a blind test; however, the uncorrected maps $\Pi^Z$ (Fig.~\ref{fig:giReconResultsPI}) are.

\begin{figure*}[htb!]
\includegraphics[width=0.95\linewidth]{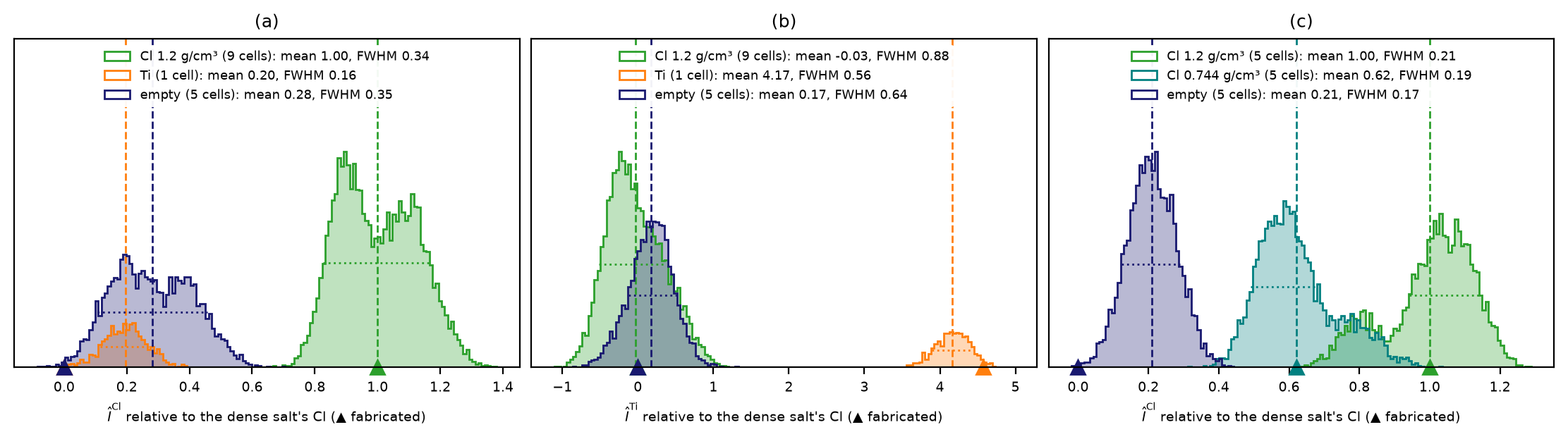}\\
\caption{Parametric-bootstrap distributions of the reconstructed relative elemental mass distributions, $\hat{I}^{Z}$, with 10~mm pixel size for (a) Cl in sample~1, (b) Ti in sample~1, and (c) Cl in sample~2. Each histogram pools all replicates of all cells of one material, so width combines statistical uncertainty with the cell-to-cell variation. Dashed lines: means; dotted lines: full width at half maximum; triangles: the fabricated values.\label{fig:bootstrap}}
\end{figure*}

Uncertainties were estimated by parametric bootstrap: each measured gamma spectrum (mask-only and sample runs) was resampled 1000 times by drawing every bin from a Poisson distribution with the measured count as its mean. The full analysis (i.e., background estimate, photopeak fits, bucket values and cell reconstruction) was repeated for each realization.  Figure \ref{fig:bootstrap} shows the pooled histogram of cells of one material across all replicates (the number of cells is given in the legend). The histograms are normalized to the dense-salt mean. Per-material histogram distribution width combines the statistical uncertainty with the cell-to-cell variation.

\subsection{PG-GI performance analysis}\label{sec:performanceAnalysis}

For sample 1, the bootstrap results in Fig.~\ref{fig:bootstrap}(a) show that a threshold would correctly segment the distribution of Cl shown in Fig.~\ref{fig:giReconResultsI}(a-ii). As expected, the Ti cell and the empty cells give indistinguishable Cl responses. Similarly, in Fig.~\ref{fig:giReconResultsI}(b-ii) and the bootstrap distribution in Fig.~\ref{fig:bootstrap}(b), we see that the Ti cell can be easily identified. The Cl cells and empty cells give overlapping Ti responses with means both far below that of the Ti cell, so the Cl 1601 keV Compton edge in the Ti window (see Sec. \ref{sec:discussion}) does not produce a significant spurious Ti signal.

For sample 2 reconstructed in Fig.~\ref{fig:giReconResultsI}(c-ii), the Cl can again be segmented from empty cells by thresholding and the relative mass of Cl on the left is clearly higher than that on the right; however, there is some crossover of the distributions. The reconstructed mass ratio is $0.62 \pm 0.03$, which agrees with the fabricated value of 0.62 within uncertainty, although Sec. \ref{sec:discussion} discusses the implication of a Cl pedestal common to all cells.

Note in the bootstrap histograms that every empty cell returns a positive Cl signal as does the Ti cell, although the cube displaces the salt; this is not noise. Propagation correction leaves this level unchanged, so the signal is not a gamma- or neutron-attenuation effect. The most likely cause is neutrons scattered by the PLA holder and the salt, captured in the Cl of neighboring cells or of the CLLBC crystal itself. Ghost imaging attributes such a response to whichever cell is illuminated.

The mask image advanced by 10.03\,mm per position along an axis tilted $0.47^\circ$ to the detector rows, while its cells measured 10.12\,mm. The mask cell edges therefore slipped by 0.09\,mm per position relative to the sample 10\,mm cells. The horizontal offset ranged from $-0.47$\,mm at the first position to $+0.70$\,mm at the last, along with a drift of 1.15\,mm vertically over the scan; the stage positions themselves repeated to 0.02\,mm between runs. Since the illumination patterns were measured in situ, the reconstruction needs no correction for this mismatch. It does mean, however, that the mask cells do not coincide with the sample cells, so each 10 mm reconstruction pixel mixes contributions from neighboring sample cells. The 1.7 mm reconstructions show this as displaced boundaries.

By comparing the reconstructed elemental mass distributions in row ii (10~mm pixel size) and row iii (1.7~mm pixel size) of Figs.~\ref{fig:giReconResultsPI} and \ref{fig:giReconResultsI}, we can observe that some of the boundaries between empty cells and Cl/Ti cells have moved. This is likely a result of the slight misalignment of the mask and sample cells and could explain some of the bimodal distribution of Cl peaks in the bootstrap results.

\section{Discussion}
\label{sec:discussion}


The spatial mapping of Ti and Cl through neutron-induced prompt-gamma emission ghost imaging has been successfully demonstrated. For sample 1, consisting of Ti and NaCl, the reconstructed element-specific maps distinguished the two materials despite their similar neutron attenuation, which would be difficult with neutron radiography alone. Parametric-bootstrap analysis (Fig.~\ref{fig:bootstrap}) shows that the Ti cell is clearly separated from all other cells in the Ti map, while in the Cl map the NaCl cells are separated from the Ti and empty cells by more than the widths of their distributions. For sample 2, the reconstructed Cl mass in the low-density region relative to the high-density region was $0.62 \pm 0.03$. However, we note that all Cl-free cells in sample 2 returned a positive Cl response of about 0.21 of the dense salt, which we attribute to scattered neutrons captured in Cl outside the illuminated cell. If this is in fact a pedestal common to all cells, then subtracting it lowers the ratio to approximately 0.52; quantitative concentration measurements may therefore require explicit scattering correction.


Direct inversion on the 10~mm grid, where the 15 measurements fully constrain the 15 unknowns, produced elemental maps in good agreement with the fabricated distributions. Cross-contamination between the element-specific maps was small: the Ti map returned no significant signal in the Cl cells, and in the Cl map the Ti cell was indistinguishable from the empty cells. The underconstrained reconstructed images with 1.7~mm pixel size, obtained by non-negative preconditioned Landweber iteration, reproduced the same overall structure but showed some cell boundaries displaced relative to the maps with 10~mm pixel size. This is consistent with the measured mask–sample misalignment (a horizontal offset varying from $-0.47$ to $+0.70$~mm across the scan and a 1.15~mm vertical drift), which, together with counting noise, limits the precision with which elemental boundaries can be located.


The 6~mm thick boric-acid mask provided sufficient neutron attenuation contrast to generate the structured illumination required for PG-GI. The mask was designed using an S-cyclic matrix to produce approximately orthogonal illumination patterns under horizontal translation. Although the measured patterns departed from ideal orthogonality, partly because of mask-positioning inaccuracies, ghost image reconstruction remained effective. Using experimentally measured illumination patterns in the forward model allows the reconstruction to account for deviations from ideal mask positioning and orthogonality, without requiring explicit correction for mask misalignment. The approximately orthogonal illumination matrix and sufficient number of measurements allowed the elemental distributions to be reconstructed directly without additional image priors. Future applications targeting higher spatial resolution or fewer illumination patterns are likely to involve underdetermined reconstruction problems, for which additional regularization using priors will become essential. In particular, the neutron radiographs acquired simultaneously with the gamma-ray spectra provide complementary structural information that could be incorporated through structure-guided total variation regularization \cite{ehrhardt2016multicontrast}. Such approaches may improve reconstruction quality when the available gamma-ray measurements are insufficient to independently resolve the desired spatial detail.


A principal limitation of the present instrument was the substantial gamma-ray background originating from components of the neutron imaging beamline, particularly the beam stop and radiographic scintillator. Background contributions were especially pronounced below approximately 0.6~MeV, restricting the range of characteristic gamma-ray energies that could be reliably analyzed. In addition to obscuring weaker photopeaks, the background increased counting noise and introduced uncertainty into the estimation of net photopeak intensities. The beam stop was designed primarily to suppress neutron backscatter rather than gamma-ray emission. The Gadox scintillator used for neutron radiography contributed to both the background and the Cl 1165~keV peak. Replacing this scintillator with a $^{6}\textrm{LiF}/\textrm{ZnS:Cu}$-based alternative may reduce gamma-ray production associated with neutron detection. Improved shielding and background suppression via the integration of a Compton veto into the gamma-ray spectrometer would expand the range of elements accessible to PG-GI and improve the precision of the reconstructed emission distributions. The present experiment also made use of dedicated background measurements to characterize gamma-ray contributions from the beamline. Background suppression may reduce, or even eliminate, the need for these measurements, allowing a greater proportion of the available acquisition time to be devoted to collecting element-specific signals.

With 4–5\% relative FWHM energy resolution of the CLLBC-SiPM gamma detector, each photopeak window contains signal from sources other than the line of interest, and these set the main systematic limits of the analysis. Neutron capture in the Gadox scintillator screen puts a Gd 1187~keV line, together with weaker natural-Gd lines from 1097 to 1187~keV, inside the Cl 1165~keV window. Two problematic Compton edges arose from the samples themselves: the Cl 1601~keV edge ($\sim$1381~keV) is inside the Ti 1382~keV window, and the H 2223~keV edge ($\sim$1994~keV) is inside the Cl 1955~keV window. This comes from neutron capture on hydrogen in the PLA holder. The Ti 1382~keV edge ($\sim$1166~keV) falls at the center of the Cl 1165~keV window but was negligible. Na-24 activation (1369~keV delayed gamma rays) rises over each run and can affect analysis of the Ti 1382~keV window. A hydrogen-free sample holder, an alternative neutron scintillator, and a higher-resolution detector would remove most of these interferences at their source.



At 7.5 h per sample for 15 pixels, the present acquisition is not faster than raster scanning. Because 89\% of the background scales with the transmitted flux, the multiplex advantage \cite{lane2020advantages} over raster scanning is modest under these conditions. The advantages demonstrated here with this proof-of-concept experiment are instead that the beam need not be collimated to the pixel size, and that a neutron radiograph is acquired simultaneously. A quantitative comparison with raster PGAI is left for future work once several of the proposed improvements have been implemented.


Future development of the PG-GI instrument should prioritize improvements in the signal-to-noise ratio of the measured gamma-ray spectra. A dedicated experimental enclosure incorporating additional shielding between the gamma-ray detector and major background sources could substantially reduce unwanted gamma-ray contributions. The enclosure could also allow the detector to be positioned closer to the sample, increasing the detected gamma-ray flux through a larger solid angle. Further improvements may be possible by positioning the experimental enclosure upstream of the radiographic detector, where the neutron flux is higher. For example, moving the enclosure approximately 5~m upstream could increase the neutron flux by a factor of four, although this would reduce the maximum accessible sample dimensions by approximately half. Improvements in spectral discrimination could also be achieved using a high-purity germanium (HPGe) detector or, at much lower efficiency, a cryogenic microcalorimeter spectrometer \cite{schreiber2025applications}; their superior energy resolution would facilitate the separation of overlapping gamma-ray lines and improve photopeak intensity estimation. However, this would need to be balanced against detector efficiency and practical operating requirements. Together, these developments could improve measurement sensitivity and reduce acquisition times, supporting future investigations of higher-resolution and potentially three-dimensional elemental imaging.

\section{Conclusions and Future Work}
\label{sec:conc}

We have successfully demonstrated neutron-induced prompt-gamma emission ghost imaging (PG-GI) as a method for recovering spatially resolved, element-specific information from prompt-gamma spectroscopy. To enable this demonstration, we modified the Dingo neutron imaging beamline at the ANSTO OPAL facility by incorporating (i) a CLLBC(Ce) gamma-ray detector with borated-polyethylene and lead shielding, and (ii) a translatable neutron-attenuation mask to provide structured illumination of the sample. By combining patterned neutron irradiation with spatially integrated gamma-ray measurements, we reconstructed element-specific emission distributions for Ti and Cl. The experimental results demonstrated the ability to distinguish materials with similar neutron attenuation and to detect differences in elemental concentration.

Future development of PG-GI will focus on (i) extending elemental mapping beyond Ti and Cl, (ii) improving spatial resolution beyond the 1~cm features demonstrated here, and (iii) extending the method to three-dimensional elemental imaging through prompt-gamma emission ghost tomography (cf.~Ref.~\cite{KingstonGhostTomography2018}). Achieving higher spatial resolution and three-dimensional imaging may require more sophisticated reconstruction methods, particularly when the number of available measurements is limited. Potential approaches include compressed sensing \cite{Manni2023synchrotron-based} and deep-learning-based reconstruction \cite{Jizhou2023nanoscale}. These developments could extend PG-GI towards higher-resolution, three-dimensional elemental mapping without requiring spatially resolving gamma-ray detectors.

\begin{acknowledgments}
AMK, FS, JJB, UG, DMP, and JMCB acknowledge the Australian Research Council (ARC) for funding through the ARC Discovery Project: DP260103354. Experiments were carried out under the ANSTO merit access program through proposal P21272 at the Dingo neutron imaging beamline at the OPAL nuclear reactor, Lucas Heights, Australia. We thank Lauren Arthur (ANSTO) for assistance with Ti and NaCl test pattern design and fabrication.
\end{acknowledgments}

\bibliography{promptGammaGi}

\end{document}